\documentclass[graybox,envcountchap]{svmult}
\usepackage{graphicx}
\usepackage{newtxtext}
\usepackage[varvw]{newtxmath}
\begin{document}
\mainmatter

\title{Universal Differential Equations for Hybrid Modeling in Process Systems Engineering: Concepts and Case Studies}
\author{Fernando Arrais Romero Dias Lima\orcidID{0009-0004-5025-3804} and\\ Marcellus G. F. de Moraes\orcidID{0000-0003-1580-3669}
and\\ M. Enis Leblebici\orcidID{0000-0003-4599-9412}
and\\ Christopher Rackauckas\orcidID{0000-0001-5850-0663}
and\\ Idelfonso B. R. Nogueira\orcidID{0000-0002-0963-6449}
and\\ Argimiro R. Secchi\orcidID{0000-0001-7297-3571}
and\\ Maurício B. de Souza Jr.\orcidID{0000-0002-1090-8958}}
\institute{Fernando Arrais Romero Dias \at Escola de Química, EPQB, Universidade Federal do Rio de Janeiro, P.O. Box 68542, Rio de Janeiro, RJ \email{farrais@eq.ufrj.br}
\and Marcellus G. F. de Moraes \at Departamento de Engenharia Química, Escola Politécnica, Universidade de São Paulo, São Paulo, SP, Brazil. \email{marcellus@usp.br}
\and M. Enis Leblebici \at Process Engineering for Sustainable Systems, Department of Chemical Engineering, KU Leuven, Agoralaan Building B, Diepenbeek \email{muminenis.leblebici@kuleuven.be}
\and Christopher Rackauckas \at Department of Mathematics, Massachusetts Institute of Technology, 77 Massachusetts Avenue, Cambridge, MA \email{accounts@chrisrackauckas.com}
\and Idelfonso B. R. Nogueira \at Chemical Engineering Department, Norwegian University of Science and Technology, Trondheim, Norway \email{idelfonso.b.d.r.nogueira@ntnu.no}
\and Argimiro R. Secchi \at Programa de Engenharia Química, PEQ/COPPE, Universidade Federal do Rio de Janeiro, P.O. Box 68542, Rio de Janeiro, RJ \email{arge@peq.coppe.ufrj.br}
\and Maurício B. de Souza Jr. \at Escola de Química, EPQB, Universidade Federal do Rio de Janeiro, P.O. Box 68542, Rio de Janeiro, RJ \email{mbsj@eq.ufrj.br}}
\maketitle

\abstract{Process Systems Engineering (PSE) increasingly requires models that combine physical consistency with data-driven flexibility. This chapter reviews Universal Differential Equations (UDEs) as a hybrid-modeling framework in which trainable functions are embedded directly into differential-equation models while the trusted mechanistic structure is retained. The chapter first positions UDEs within the broader landscape of hybrid models used in PSE, emphasizing their natural connection to serial hybrid formulations. It then introduces the UDE concept, highlights its distinction from related approaches such as purely black-box models and physics-informed neural networks, and discusses key numerical and practical aspects, including model construction, training through differential-equation solvers, sensitivity analysis, and extrapolation behavior. Representative applications are discussed across adsorption and chromatography, crystallization and dissolution, and oil and gas production systems, showing that the relevance of UDEs is methodological rather than sector-specific. Overall, this chapter adopts the view that UDEs are particularly well suited to problems in which the governing dynamic structure is known, but key constitutive, kinetic, or algebraic relations cannot be reliably specified. The UDE-based hybrid modeling approach has proven to be an efficient and flexible methodology in these cases, with strong potential for a wide range of PSE tasks. In such settings, they provide a promising route to hybrid models that are physically meaningful, numerically tractable, and suitable for simulation, optimization, and control.}

\noindent\textit{This manuscript has been accepted for publication as a chapter in the book Scientific Machine Learning for Predictive Modeling: Bridging Data-Driven and Physics-Based Approaches in Computational Science and Engineering, edited by A. Cunha Jr, F. P. Santos, F. A. Rochinha, A. L. G. A. Coutinho, to be published by Springer Nature. The final authenticated version will be available through Springer Nature.}\par\medskip

\section{Introduction}

Process Systems Engineering (PSE) relies on mathematical models to support analysis, design, monitoring, optimization, and control of chemical and biochemical processes \cite{vonstosch2014hybrid, sharma2022hybrid}. In this context, the choice of modeling paradigm is rarely trivial \cite{sharma2022hybrid}. first principles models offer physical interpretability and can extrapolate more reliably when their assumptions remain valid, but they are often limited by structural simplifications, uncertain constitutive relations, and parameters that are difficult to identify in practice. Purely data-driven models, in contrast, can capture nonlinear input–output relationships with high flexibility. However, they typically require large and informative datasets and may generalize poorly outside the training domain due to the lack of physical inductive bias and structural constraints \cite{vonstosch2014hybrid, psichogios1992hybrid}.

These limitations have motivated the growing use of hybrid models, which combine mechanistic structure with data-driven components \cite{vonstosch2014hybrid}. In PSE, this approach is attractive because it allows the modeler to preserve conservation laws, transport constitutive equations, and other physically meaningful relations while introducing flexible terms to represent poorly known kinetics, closure relations, source terms, or algebraic dependencies \cite{santana2023systematic}. This general idea is not new, since early contributions already showed that combining first principles knowledge with neural networks could improve process-model accuracy while preserving interpretability and engineering relevance \cite{psichogios1992hybrid}. More recently, the increased availability of computational tools, automatic differentiation, and differentiable solvers has made such combinations considerably more practical for dynamic systems of realistic complexity \cite{rackauckas2020ude,ma2021comparison}.

An important concept currently in PSE is that of digital twins. A digital twin is a digital representation of a physical system. It aims to generate actions to be applied to the physical system in real time and is used to support decision-making in tasks such as fault detection and diagnosis, prognostics, monitoring, predictive maintenance, scenario analysis, optimization of key performance indicators (KPIs), advanced control, etc \cite{qi2021digitaltwin}.
One of the key ingredients of a digital twin is the use of a process model that should be updated as the process evolves during its life cycle. In this context, the use of hybrid models, which combine data-driven and mechanistic components, can be instrumental. Depending on the problem structure, the retained physics, and the quality of the available data, hybrid modeling may improve predictive accuracy and reduce reliance on purely empirical parameterizations. In some cases, it may also support better extrapolation than purely black-box alternatives. However, these advantages are not universal and depend strongly on modeling choices and on the system under study.
Within this hybrid modeling paradigm, universal differential equations (UDEs) have emerged as a powerful scientific machine learning framework. UDEs integrate mechanistic knowledge, typically expressed through differential equations derived from first principles, with data-driven components such as neural networks embedded directly into the governing equations. This formulation allows one or more uncertain terms in a differential equation model to be represented by trainable components, while the remaining structure is retained from physical knowledge.

Rackauckas et al. \cite{rackauckas2020ude} formalized UDEs as differential-equation models in which one or more terms are represented by universal approximators, such as neural networks, while the remaining structure is retained from physical or mechanistic knowledge. From a PSE perspective, UDEs are attractive because they provide a middle ground in which unknown parts of the governing equations can be learned from data while preserving the dynamic structure of the process. In applications where the governing structure is known but one or more constitutive elements remain uncertain, this strategy has often improved predictive performance relative to either purely mechanistic or purely data-driven alternatives. Nevertheless, the extent of such improvement is application-dependent and should not be interpreted as a general guarantee \cite{nogueira2022udeadsorption,santana2023systematic}.

This viewpoint is closely related to the classification of hybrid models in the PSE literature. In the framework of von Stosch et al. \cite{vonstosch2014hybrid}, UDEs are most naturally associated with serial hybrid structures in which an empirical component replaces a missing term in a mechanistic model. Santana et al. \cite{santana2023systematic} emphasize that such a strategy is especially attractive when the governing structure is known but one or more constitutive elements remain uncertain. In these situations, hybrid models can improve predictive performance and reduce dependence on restrictive assumptions, while maintaining a representation that remains meaningful for engineering analysis, optimization, and control \cite{santana2023systematic}.

Recent applications illustrate this potential across different classes of process systems. UDE-based models have been used for multicomponent adsorption systems, where the hybrid formulation improved the description of competitive adsorption while preserving the underlying transport structure \cite{nogueira2022udeadsorption}. Similar ideas have been extended to nonlinear advection--diffusion--sorption systems, where hybrid modeling and model discovery were combined in a systematic workflow \cite{santana2023systematic}. They have also been explored in oil and gas applications such as gas-lifted production systems, in which a hybrid model was used to replace uncertain algebraic relations and improve predictive performance for dynamic modeling and optimization-oriented applications \cite{faria2024gaslift}. Related developments include hybrid modeling of membrane separation units for CO$_2$ removal from natural gas, where, among the hybrid models considered, a spatial UDE formulation was used to represent permeability relations within the mass balance along the axial coordinate \cite{goncalves2023membrane}. These examples suggest that the relevance of UDEs is not limited to a single unit operation or sector.
Rather, they provide a general strategy for equation-level hybridization in dynamic process models.

Despite this promise, UDEs should not be viewed as a plug-and-play solution. Their successful use depends on several modeling choices, including which terms should remain mechanistic, which should be learned, how the hybrid structure should be regularized, and how gradients should be computed efficiently and robustly through differential-equation solvers \cite{rackauckas2020ude,ma2021comparison}. In addition, questions of interpretability, identifiability, extrapolation, and data efficiency remain central when these models are deployed in engineering settings \cite{vonstosch2014hybrid,santana2023systematic}.

This chapter presents UDEs as a general methodology for hybrid modeling in PSE rather than as a tool tied to any single application domain. The objective is to position UDEs within the broader hybrid-modeling landscape, explain their mathematical and computational foundations, and discuss how they can be constructed, trained, interpreted, and evaluated for engineering use. Representative examples from the recent literature are used to illustrate the breadth of the approach, but the emphasis is placed on concepts, modeling choices, and practical implications. In this way, the chapter aims to provide a concise and application-oriented overview of how UDEs can support the next generation of hybrid models for process analysis, monitoring, optimization, and control.

\section{Hybrid Modeling in Process Systems Engineering}

Hybrid modeling has become an important strategy in PSE because many processes are only partially understood from first principles, while purely data-driven models often lack robustness and physical meaning \cite{sharma2022hybrid}. In this context, hybrid models combine mechanistic structure with empirical components, allowing known balances and constraints to be preserved while uncertain relations are learned from data \cite{vonstosch2014hybrid}. Sansana et al. \cite{sansana2021hybrid} review these developments, emphasizing that combining first principles models with machine learning can enhance monitoring, control, optimization, and design in chemical and biochemical processes while providing more robust and interpretable models.

This combination is especially attractive in PSE because model uncertainty is rarely distributed uniformly across the full process description. In many cases, conservation laws and overall process structure are well established, whereas kinetics, transport closures, constitutive relations, or algebraic dependencies remain uncertain. Hybrid models therefore allow flexibility to be introduced selectively in regions of the model where uncertainty is concentrated, provided that these regions are properly identified, without discarding the mechanistic basis of the model \cite{vonstosch2014hybrid,santana2023systematic,frandsen2025screening}. As a result, these models can provide a useful compromise between interpretability and predictive accuracy. However, the extent of these benefits is problem dependent and depends strongly on the retained mechanistic structure, the quality and informativeness of the available data, and the way the empirical component is embedded in the model \cite{sharma2022hybrid,frandsen2025screening,caprio2023batch}.

Schubert et al. \cite{schubert1994hybrid} demonstrated this concept in bioprocess optimization and control by integrating differential-equation models with neural networks and a fuzzy expert system, enabling improved state estimation, prediction, feed-rate optimization, and control in a fed-batch yeast production process. Philipps et al. \cite{philipps2024ude} highlight the potential of UDEs for modeling complex biological systems while also noting challenges related to training under stiff dynamics, noisy measurements, and limited data. Complementing these developments, Loman and Baker \cite{loman2025identifiability} examined parameter and functional identifiability in UDEs applied to chemical reaction networks, distinguishing between the recoverability of mechanistic parameters and that of the neural network components. Their results indicate that replacing unknown mechanisms with neural network representations generally does not compromise the ability to estimate the parameters of the mechanistic model structure.

\begin{figure}[htbp]
\centering
\includegraphics[width=1\textwidth]{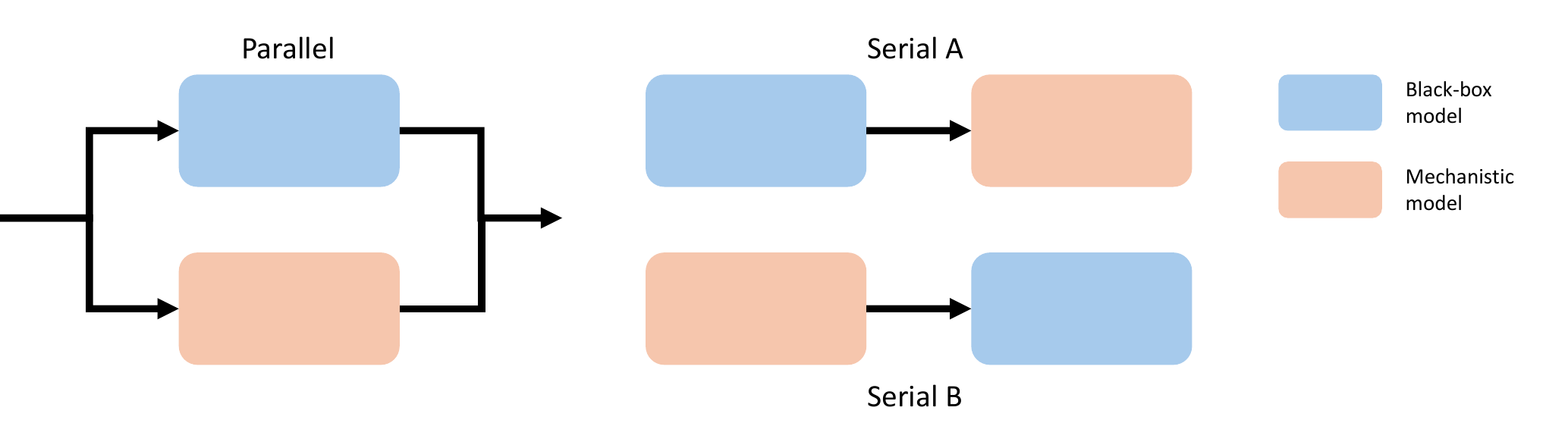}
\caption{Main classes of hybrid models used in Process Systems Engineering, including parallel, serial A, and serial B structures. In parallel structures, the empirical model acts alongside the mechanistic model, typically correcting its residual error at the output level. In serial A structures, the empirical component is embedded within the mechanistic model and replaces or corrects an uncertain constitutive, kinetic, or closure term. In serial B structures, the mechanistic model is used upstream to provide features or intermediate quantities to a subsequent data-driven model. The figure emphasizes that the main distinction among these classes is the location and functional role of the data-driven block within the overall hybrid-model architecture.}
\label{fig:hybrid_taxonomy}
\end{figure}

Figure~\ref{fig:hybrid_taxonomy} summarizes the main classes of hybrid models commonly discussed in the literature. In parallel structures, the empirical model is used to compensate for the residual error of the mechanistic model \cite{vonstosch2014hybrid}. In serial A structures, the empirical component replaces an uncertain term within the mechanistic equations. In serial B structures, the mechanistic model is used upstream of a data-driven predictor \cite{santana2023systematic,sharma2022hybrid, rebello2024esp}. This classification remains useful because it links the location of the data-driven block to the source of model uncertainty.

Among these alternatives, serial A is particularly relevant for dynamic process systems. When the governing equations are largely known but some embedded relation is uncertain, only that term needs to be learned from data \cite{schweidtmann2024review}. This can lead to models that retain physical interpretability while improving predictive flexibility, although the extent of this benefit depends on the specific hybrid structure, the available data, and the intended prediction regime \cite{vonstosch2014hybrid,sharma2022hybrid}. Recent studies also show that the training strategy can influence robustness and extrapolation. For example, Caprio et al.~\cite{caprio2023batch} compared serial and parallel training strategies for a batch separation process, while Frandsen et al.~\cite{frandsen2025screening} systematically screened different hybrid structures for chromatography models and highlighted both their potential and their extrapolation limits.

Within this broader landscape, UDEs occupy a particularly important position. A UDE arises when one or more terms in a differential-equation model are represented by a universal approximator, while the remaining structure is retained from physical knowledge \cite{rackauckas2020ude}. In the language of hybrid modeling, this corresponds naturally to serial A hybridization for dynamic systems \cite{santana2023systematic,sharma2022hybrid}. This interpretation is useful because it shows that UDEs are not detached from the hybrid-modeling literature, but rather provide a mathematically explicit way to embed trainable components directly into differential-equation models.
This equation-level perspective is particularly attractive for PSE applications in which the dynamic structure is trusted but some constitutive or algebraic relation remains difficult to specify \cite{nogueira2022udeadsorption, lima2023crystallization}.

From an engineering perspective, the central modeling decision is to preserve the parts of the model that are trusted to extrapolate well, such as balances, known transport structure, or thermodynamic constraints, and to introduce flexibility only where uncertainty is concentrated. In other words, the empirical component should ideally be placed where it corrects a specific deficiency in the mechanistic model, rather than replacing structure that is already physically meaningful. This is one of the main reasons why serial A formulations are particularly attractive in PSE, because they allow the modeler to learn only the uncertain relation while retaining the broader process logic.

\section{Universal Differential Equations}

Universal differential equations (UDEs) provide a natural extension of hybrid modeling to dynamical systems. In this framework, a differential-equation model is defined fully or partially by a universal approximator, while the remaining structure is preserved from prior physical or mechanistic knowledge \cite{rackauckas2020ude,nogueira2022udeadsorption,rackauckas2019diffeqflux}. In its simplest form, a UDE can be written as
\begin{equation}
\frac{d\mathbf{x}}{dt}=f\!\left(\mathbf{x},\mathbf{u},t;\boldsymbol{\phi},\mathcal{N}_{\boldsymbol{\theta}}(\mathbf{x},\mathbf{u},t)\right),
\label{eq:ude_general}
\end{equation}
where $\mathbf{x}$ denotes the state vector, $\mathbf{u}$ represents inputs or operating conditions, $\boldsymbol{\phi}$ collects the known physical parameters, and $\mathcal{N}_{\boldsymbol{\theta}}(\cdot)$ is a trainable universal approximator, often an artificial neural network. In this formulation, $\boldsymbol{\phi}$ and $\mathcal{N}_{\boldsymbol{\theta}}(\cdot)$ play different but coupled roles. The parameters $\boldsymbol{\phi}$ describe the retained mechanistic part of the model, such as transport coefficients, geometric quantities, or thermodynamic constants, whereas $\mathcal{N}_{\boldsymbol{\theta}}(\cdot)$ represents the uncertain constitutive contribution that cannot be specified reliably from first principles alone. These two components do not act independently. Rather, the neural network output enters through the mechanistic operator $f(\cdot)$, so that the learned term is constrained by the surrounding physical structure, which effectively reduces the hypothesis space and enforces implicit physical consistency. Therefore, the neural network is not asked to reproduce the full system dynamics, but only the part of the model that remains uncertain \cite{rackauckas2020ude}. Depending on the application, $\boldsymbol{\phi}$ may be treated as fixed from prior mechanistic modeling or estimated jointly with $\boldsymbol{\theta}$ during training, which has important implications for identifiability and for the interpretation of the learned correction term \cite{santana2023systematic,sharma2022hybrid}.

A key feature of the UDE formulation in Equation 1.1 is that it generalizes neural ordinary differential equations (NODEs), which can be expressed as

\begin{equation}
\frac{d\mathbf{x}}{dt}=\mathcal{N}_{\boldsymbol{\theta}}(\mathbf{x},t) ,
\label{eq:node_general}
\end{equation}

where the system dynamics are here fully represented by a neural network $\mathcal{N}_{\boldsymbol{\theta}}(\cdot)$ with parameters $\mathbf{\theta}$. Rackauckas et al. \cite{rackauckas2019diffeqflux} describe neural differential equations as a wider family in which machine learning models can be embedded into ordinary, stochastic, delay, hybrid, and other differential-equation systems, thereby connecting machine learning with the full numerical machinery of scientific computing. This broader view is highly relevant for PSE, where realistic models often involve stiffness, algebraic constraints, transport phenomena, events, and multiscale dynamics.

The key modeling choice in a UDE is not whether to use machine learning, but rather which term should remain mechanistic and which should be learned. In chemical and process systems, the retained part usually includes conservation laws and other trusted structural relations, whereas the learned part may represent kinetics, source terms, closures, equilibrium relations, or phenomenological corrections \cite{sharma2022hybrid,santana2023systematic}. In this sense, UDEs are most useful when the physical structure of the process is known but the constitutive description is incomplete, oversimplified, or difficult to parameterize directly from available experiments.

A useful practical intuition is that the neural network should be assigned to the part of the model that is difficult to specify mechanistically but still strongly influences the observed dynamics \cite{sharma2022hybrid}. Typical candidates include kinetic laws, closure relations, source terms, or equilibrium expressions for which available first-principles structure is incomplete or too restrictive. In contrast, quantities such as conservation equations, known geometric relations, and other trusted structural constraints are usually better retained in mechanistic form. Making this distinction carefully is important because it affects both interpretability and performance. The more physically grounded structure is preserved, the easier it becomes to understand what the learned component is correcting, but the less freedom the model has to compensate for broader misspecification.

\begin{figure}[htbp]
\centering
\includegraphics[width=0.7\textwidth]{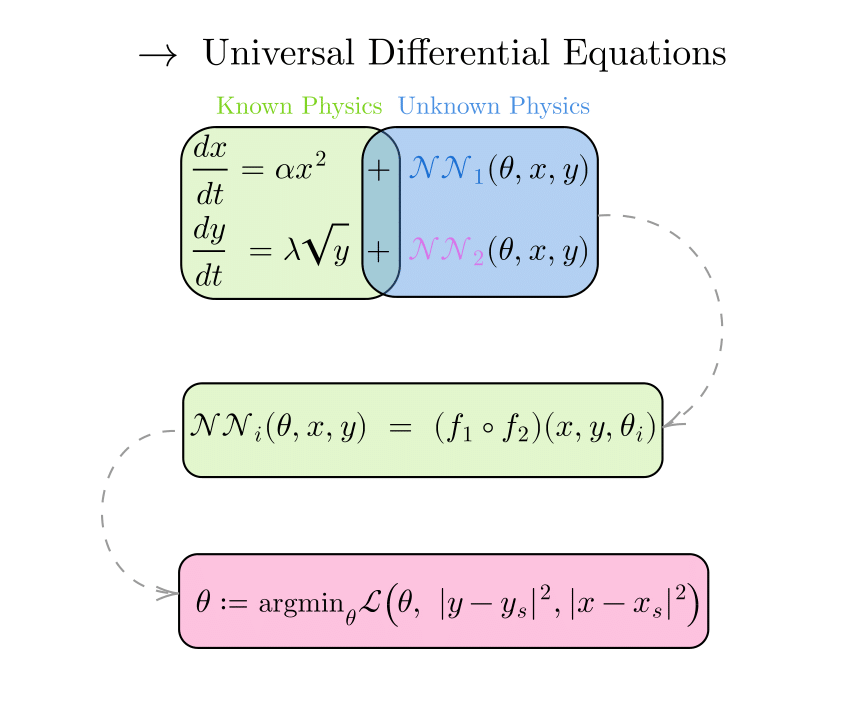}
\caption{Conceptual representation of a universal differential equation, in which known physics is retained and unknown physics is represented by a trainable universal approximator. Adapted from Lima et al.~\cite{lima2025digitalreview}}
\label{fig:ude_concept}
\end{figure}

Figure~\ref{fig:ude_concept} illustrates this idea. The known physics defines the differential-equation backbone, while the unknown physics is replaced by a trainable approximator. The model parameters are then estimated by comparing model predictions with observed data \cite{nogueira2022udeadsorption}. This is a major conceptual difference from purely black-box time-series models, since the learned component is not asked to represent the full process behavior, but only the part that is not already described by the mechanistic equations.

Another useful distinction is between UDEs and Physics-Informed Neural Networks (PINNs). Both belong to the broader effort of combining physics and machine learning, but they do so in different ways. In a UDE, the mechanistic model remains explicit and the trainable term is embedded directly in the governing equations. In many PINN formulations, by contrast, the neural network represents the solution itself and physical laws enter primarily through residual penalties in the loss function \cite{rackauckas2020ude,faria2024pinncontrol}. This distinction is important in PSE because the two approaches lead to different numerical and modeling workflows. Recent process studies have shown that PINNs can be attractive for data-driven control and optimization when physical constraints are available, but they still require careful training and architecture design \cite{faria2024pinncontrol,faria2025gaslift}. In this sense, UDEs address a model-structure completion problem, whereas PINNs are primarily formulated as solution approximation frameworks.

The practical success of a UDE depends strongly on how it is trained. Since the output of the universal approximator affects the solution of the differential equation, model fitting requires differentiating through the solver. This is one of the reasons why recent progress in differentiable programming, automatic differentiation, and sensitivity analysis has been central to the development of UDEs \cite{rackauckas2020ude,ma2021comparison, rackauckas2019diffeqflux}. Ma et al.~\cite{ma2021comparison} showed that the choice between discrete sensitivity analysis through automatic differentiation and continuous adjoint methods depends on problem size and structure. Their work showed that forward-mode automatic differentiation can be advantageous for relatively small systems, whereas continuous adjoint methods tend to become more attractive as system size increases. They also highlighted that stiffness, events, delays, and algebraic constraints can strongly influence which differentiation strategy is most reliable in practice \cite{ma2021comparison}.

This numerical aspect is particularly relevant in PSE. Many process models are stiff, involve partial differential equations before spatial discretization, or include switching and event handling. In such settings, the main challenge is not only to fit the trainable term accurately, but also to do so in a stable and computationally efficient way. As a practical guideline, forward sensitivity analysis or forward-mode automatic differentiation is often attractive when the number of trainable parameters is relatively small and the system dimension is moderate, since the resulting derivatives can be accurate and straightforward to compute. In contrast, adjoint-based approaches tend to become more attractive when the number of trainable parameters is large, as in neural network-based hybrid models, because their computational cost scales more favorably with parameter dimension. However, for stiff systems, discontinuities, or event-driven dynamics, adjoint methods may become less robust or more difficult to implement reliably, so direct sensitivity approaches can still be preferable despite the higher cost. For this reason, the best strategy depends not only on nominal efficiency, but also on the numerical properties of the underlying process model \cite{santana2023systematic, rackauckas2020ude, rackauckas2019diffeqflux}.

UDEs are therefore best understood as a mathematically explicit form of equation-level hybridization. They retain the trusted part of the scientific model, introduce flexibility only where knowledge is missing, and rely on modern sensitivity-analysis tools to enable training. This combination makes them a promising methodology for process modeling when interpretability, physical structure, and predictive adaptability must all be considered simultaneously.

In summary, the main appeal of an UDE is not simply that it combines differential equations with neural networks, but that it allows the modeler to decide explicitly where data-driven flexibility is most valuable. The approach is therefore best viewed as a structured compromise. It seeks to preserve the explanatory power of mechanistic modeling while using trainable functions only where the available physics is incomplete.

\section{Numerical and Practical Aspects of Universal Differential Equations}

Once the role of UDEs within hybrid modeling is established, the next step is to define how such models are built in practice. In PSE, this construction typically begins with a mechanistic model that already captures the main process structure, such as conservation equations, transport relations, or thermodynamic constraints. The goal is then not to replace the full model, but to identify which term or submodel should be learned from data \cite{vonstosch2014hybrid,sharma2022hybrid,santana2023systematic}. This choice is central, since the success of a UDE depends strongly on whether the retained mechanistic backbone is appropriate and whether the learned term is sufficiently informed by the available measurements.

For a general dynamical system, the hybrid model can be written as in Equation 1.1, which represents a model in which the trainable component is embedded within a constitutive term, source term, closure relation, or algebraic expression. A specific structure with additive terms can be written as

\begin{equation}
\frac{d\mathbf{x}}{dt}=f_{\mathrm{phys}}(\mathbf{x},\mathbf{u},t;\boldsymbol{\phi})+
f_{\mathrm{ml}}(\mathbf{x},\mathbf{u},t;\boldsymbol{\theta}),
\label{eq:ude_split}
\end{equation}

Equation~\ref{eq:ude_split} represents a common, but not universal, UDE structure. The additive decomposition assumes that the uncertain part of the dynamics can be represented as a correction to a baseline mechanistic model. This is appropriate when the known physics provides a reasonable structural backbone and the missing effects act as an additional source term, closure correction, or constitutive adjustment. However, this assumption may be inadequate when the unknown contribution interacts with the known physics in a multiplicative, implicit, or strongly state-dependent manner that cannot be represented well as a simple additive term. From an identifiability perspective, this decomposition also requires care, since an overly flexible learned term may compensate for deficiencies in the mechanistic model, making it difficult to distinguish between mechanistic misspecification and genuine learned corrections. In practice, the empirical contribution is often represented by an artificial neural network because of its flexibility and differentiability, although other universal approximators can also be used~\cite{rackauckas2020ude,rackauckas2019diffeqflux}. This formulation preserves the process structure while allowing the unknown part of the model to adapt to data.

A practical workflow for constructing a UDE usually involves four steps. First, the modeler defines the mechanistic structure and identifies the uncertain term to be replaced or corrected. Second, the input variables to the trainable component are selected from physically meaningful quantities, such as states, manipulated variables, local driving forces, or thermodynamic conditions. Third, a suitable approximator architecture is chosen, together with the loss function and any regularization terms. Fourth, the resulting differential-equation model is trained by repeatedly solving the governing equations and updating the trainable parameters from data \cite{rackauckas2020ude,santana2023systematic}. In this sense, training a UDE is a parameter-estimation problem in which part of the parameterized structure is itself a flexible function approximator.

The loss function is typically based on the error between model predictions and observations:
\begin{equation}
\mathcal{L}(\boldsymbol{\theta})=
\sum_{i=1}^{N}
\left\|
\mathbf{y}_{i}^{\mathrm{obs}}-\mathbf{y}_{i}^{\mathrm{mod}}(\boldsymbol{\theta}, \boldsymbol{\phi})
\right\|^{2}
+\lambda\,\mathcal{R}(\boldsymbol{\theta}, \boldsymbol{\phi}),
\label{eq:ude_loss}
\end{equation}
where $y_i^{\mathrm{obs}}$ denotes the observed data and $y_i^{\mathrm{mod}}$ denotes the corresponding model prediction obtained by solving the hybrid differential-equation system for a given parameter set. The regularization term $\mathcal{R}(\boldsymbol{\theta})$ is introduced to control the flexibility of the trainable component and to discourage physically implausible behavior. In practice, it may include standard weight penalties, smoothness constraints, bounds on the network output, or physics-motivated penalties designed to enforce properties such as monotonicity, positivity, or consistency with known limiting behavior. The coefficient $\lambda$ controls the trade-off between data fitting and model regularity. If $\lambda$ is too small, the learned term may overfit the training data; if it is too large, the model may become overly restrictive and fail to capture the missing dynamics \cite{sharma2022hybrid,lima2025digitalreview}. Depending on the problem formulation, the loss may be written only as a function of $\boldsymbol{\theta}$ when the mechanistic parameters $\boldsymbol{\phi}$ are fixed, or as a function of both $\boldsymbol{\theta}$ and $\boldsymbol{\phi}$ when these quantities are estimated jointly.

Training requires gradients of the loss with respect to the model parameters, which in turn means differentiating through the numerical solution of the differential equations. This is one of the defining computational aspects of UDEs. Santana et al.~\cite{santana2023systematic} emphasized that, for stiff PDE-derived systems, stability and efficiency must be assessed for the specific application, since the best sensitivity and solver combination is problem dependent.

This solver-awareness is particularly important in PSE, where many systems are stiff, multiscale, or event-driven. In such cases, model construction cannot be separated from numerical implementation. For systems with smooth and nonstiff dynamics, explicit solvers may provide efficient training when step sizes remain well behaved. However, many process models involve fast and slow time scales simultaneously, which often makes stiff integrators more appropriate in order to maintain stability and avoid excessively small time steps \cite{ma2021comparison,santana2023systematic}. If the model includes discrete events, switching logic, or discontinuities, the training procedure must also account for the fact that gradient computation can become less reliable near event times. Similarly, when the UDE is derived from a PDE after spatial discretization, the resulting semi-discrete system may become large and stiff, making the joint choice of discretization, solver, and sensitivity method particularly important. In practice, stable training often benefits from starting with the simplest hybrid structure that is numerically well posed and only then increasing model flexibility if the data justify it. For example, Caprio et al.~\cite{caprio2023batch} found that the robustness of the estimated parameters depended on the training approach, when comparing serial and parallel modeling architectures for batch separation.

From a practical standpoint, three questions are particularly relevant prior to training a UDE. First, does the retained mechanistic model exhibit stiffness, discontinuities, or event-driven behavior? Second, is the number of trainable parameters sufficiently small for forward sensitivity methods to remain computationally feasible, or large enough to warrant the use of adjoint-based approaches? Third, are the available data sufficiently informative to support the estimation of a flexible learned component without compromising structural or practical identifiability? Framing the problem in these terms helps guide the selection of appropriate solvers and training strategies, ensuring compatibility not only with the mathematical formulation, but also with the numerical properties and conditioning of the underlying dynamical system.

Another important design choice concerns interpretability after training. Although the ANN in a UDE acts as a universal approximator, it does not need to remain the final representation of the unknown physics. Santana et al.~\cite{santana2023systematic} showed that sparse and symbolic regression can be applied to the trained ANN in order to recover simpler constitutive expressions. This is attractive in engineering because the learned term can then be replaced by a compact analytical correlation, reducing computational cost and improving transparency. In this sense, UDEs can serve not only as predictive hybrid models, but also as intermediate tools for model discovery \cite{santana2023systematic,lima2025digitalreview}.

From a practical viewpoint, a well-constructed UDE should therefore satisfy three conditions. It should preserve the trusted process structure, it should introduce trainable flexibility only where knowledge is missing, and it should remain numerically trainable under the available solver and data conditions. When these conditions are met, UDE-based hybrid models can provide a useful compromise between mechanistic interpretability and data-driven adaptability, making them suitable for simulation, soft sensing, optimization, and control-oriented applications in PSE \cite{sharma2022hybrid, faria2024gaslift}. Taken together, these practical considerations show that UDE construction is not only a matter of selecting a neural network architecture. It is a modeling exercise in which the placement of the learned term, the numerical properties of the retained equations, and the informativeness of the available data must all be aligned. A well-designed UDE is therefore one in which the learned flexibility is introduced deliberately, rather than simply added wherever the mechanistic model performs poorly.

\section{Applications and Representative Examples in Process Systems Engineering}

The works discussed in this chapter show that UDE-based and related physics-guided hybrid models are already relevant to several application domains in PSE. Their importance does not arise from a single unit operation, but from a common modeling situation in which the overall process structure is known, while one or more embedded relations remain uncertain or too restrictive for accurate prediction \cite{santana2023systematic,lima2023crystallization}. In these cases, hybridization allows the modeler to preserve the trusted balances and transport relations while using trainable functions to represent kinetics, equilibrium laws, source terms, or algebraic closures \cite{nogueira2022udeadsorption,faria2024gaslift,sharma2022hybrid}.

These examples are most informative when interpreted relative to their mechanistic baselines. The central question is not only whether the hybrid model improves the fit to data, but also what kind of improvement is obtained, under which operating conditions it appears, and whether it is accompanied by losses in interpretability or extrapolation capability. In most cases, the value of UDE-based hybridization emerges when the mechanistic backbone remains reliable but one or more embedded relations are too uncertain or too restrictive to represent the observed behavior accurately.

A first class of applications is found in adsorption and chromatographic separation. In these systems, the transport model is typically known from first principles, while constitutive descriptions of competitive adsorption and uptake may be difficult to specify under multicomponent conditions. Nogueira et al.~\cite{nogueira2022udeadsorption} addressed this difficulty by developing a Universal Ordinary Differential Equation (UODE) framework for multicomponent adsorption separation systems. In their formulation, the physical ODE structure of the packed-bed model was preserved, while neural networks replaced the conventional equilibrium and mass-transfer relations. This allowed the hybrid model to learn competitive adsorption behavior directly from breakthrough data without requiring a pre-identified multicomponent isotherm. A related idea was explored by Regufe et al.~\cite{regufe2021membrane}, who proposed a hybrid ODE--ANN framework for flat-sheet supported liquid membrane separation. In that case, the phenomenological model retained the transient mass balances, while the ANN was used to represent the mass-transfer resistance, allowing the hybrid model to describe lithium and other metal-ion separations more accurately than the phenomenological model alone.

The same application domain was later explored more systematically by Frandsen et al. \cite{frandsen2025screening}, who compared ten neural network-based hybrid model structures for chromatography processes. As shown in Figure 1.3, the comparison includes the mechanistic model (MM) and hybrid models HM1--HM10, each evaluated with one or two neural network layers. The red, blue, and green bars report the training mean squared error (MSE), the nonreactive binary test MSE, and the reaction test MSE, respectively, while the dashed horizontal line marks the mechanistic model test error used as a baseline. The figure shows that several hybrid models achieved low training error and, in some cases, lower interpolation error on the nonreactive binary test than the mechanistic model. However, the reaction test remains considerably more challenging, and improved extrapolation is observed only for some of the more structured hybrid models. In particular, the hybrid model structures with more mechanistic information enforced into the adsorption term, especially HM5--HM10, perform more consistently than the more flexible structures HM1--HM4. The performance of hybrid models depends not only on the inclusion of trainable components, but also on how much physical structure is retained and on whether the task is closer to interpolation or genuine extrapolation \cite{frandsen2025screening}.

\begin{figure}[htbp]
\centering
\includegraphics[width=0.7\textwidth]{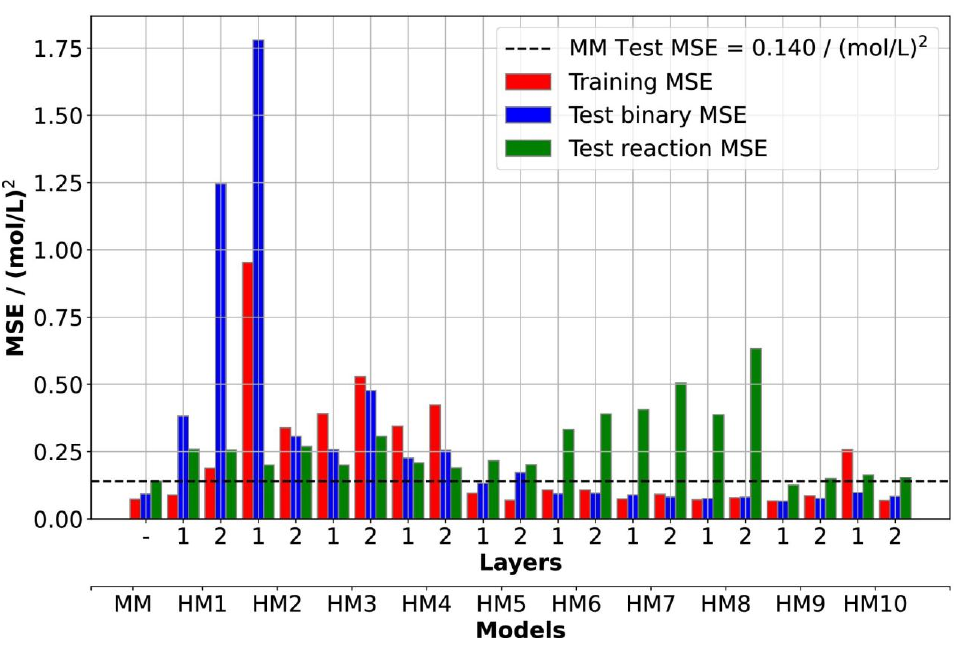}
\caption{Comparison of the mechanistic model (MM) and hybrid model structures HM1--HM10 for a chromatography application, using the best-performing one- and two-layer neural network implementations for each structure. Red bars denote training mean squared error (MSE), blue bars denote test MSE for a nonreactive binary case, and green bars denote test MSE for a reaction case. The nonreactive binary test represents a less demanding generalization task, closer to interpolation within the modeled domain, whereas the reaction test is more challenging and serves as a stronger indicator of extrapolation capability. The dashed horizontal line marks the mechanistic model test error used as a baseline. The figure shows that several hybrid models achieve low training error and, in some cases, improved performance on the nonreactive binary test, but only some of the more structured hybrid formulations maintain competitive performance on the reaction test. This highlights that the success of hybridization depends not only on fitting accuracy, but also on the retained physical structure and on the type of prediction task considered. Adapted from Frandsen et al.~\cite{frandsen2025screening}.}
\label{fig:chromatography_screening}
\end{figure}

Another relevant application area is crystallization. This is a particularly instructive domain because mechanistic modeling is well developed through population balance equations, yet the constitutive expressions for nucleation, growth, and dissolution can still be highly uncertain. In fact, the use of hybrid strategies in crystallization predates the recent UDE literature. Early studies by Lauret et al.~\cite{lauret2001sucrose}, Georgieva et al.~\cite{georgieva2003batch}, and Galvanauskas et al.~\cite{galvanauskas2006dynamic} already combined neural networks with mechanistic crystallization models for sugar processes, showing that uncertain kinetic terms such as growth, nucleation, and agglomeration could be learned from data while preserving the mass-balance and population-balance structure. More recently, Sitapure and Kwon~\cite{sitapure2023tst} extended this hybrid-modeling logic by combining time-series transformers with population balance equations for batch crystallization, further illustrating that the integration of trainable models with mechanistic particle-balance descriptions has become an active research direction. Recent review work also highlights crystallization as a domain in which hybrid and physics-guided models are particularly promising because they can combine mechanistic structure with flexible learned components in systems where first principles modeling alone remains restrictive \cite{lima2025digitalreview}.

Within this context, Lima et al.~\cite{lima2023crystallization} showed that UDEs can be integrated with crystallization models so that uncertain kinetic relations are learned from data while the mechanistic structure of the process is preserved. A more focused dissolution example was later presented by Lima et al.~\cite{lima2025paracetamolude} for paracetamol batch dissolution in ethanol. In that work, a neural network was used to calculate the dissolution-rate term, while the concentration and the moments of the crystal size distribution were still obtained from the population balance equations. 

\begin{figure}[htbp]
\centering
\includegraphics[width=0.6\textwidth]{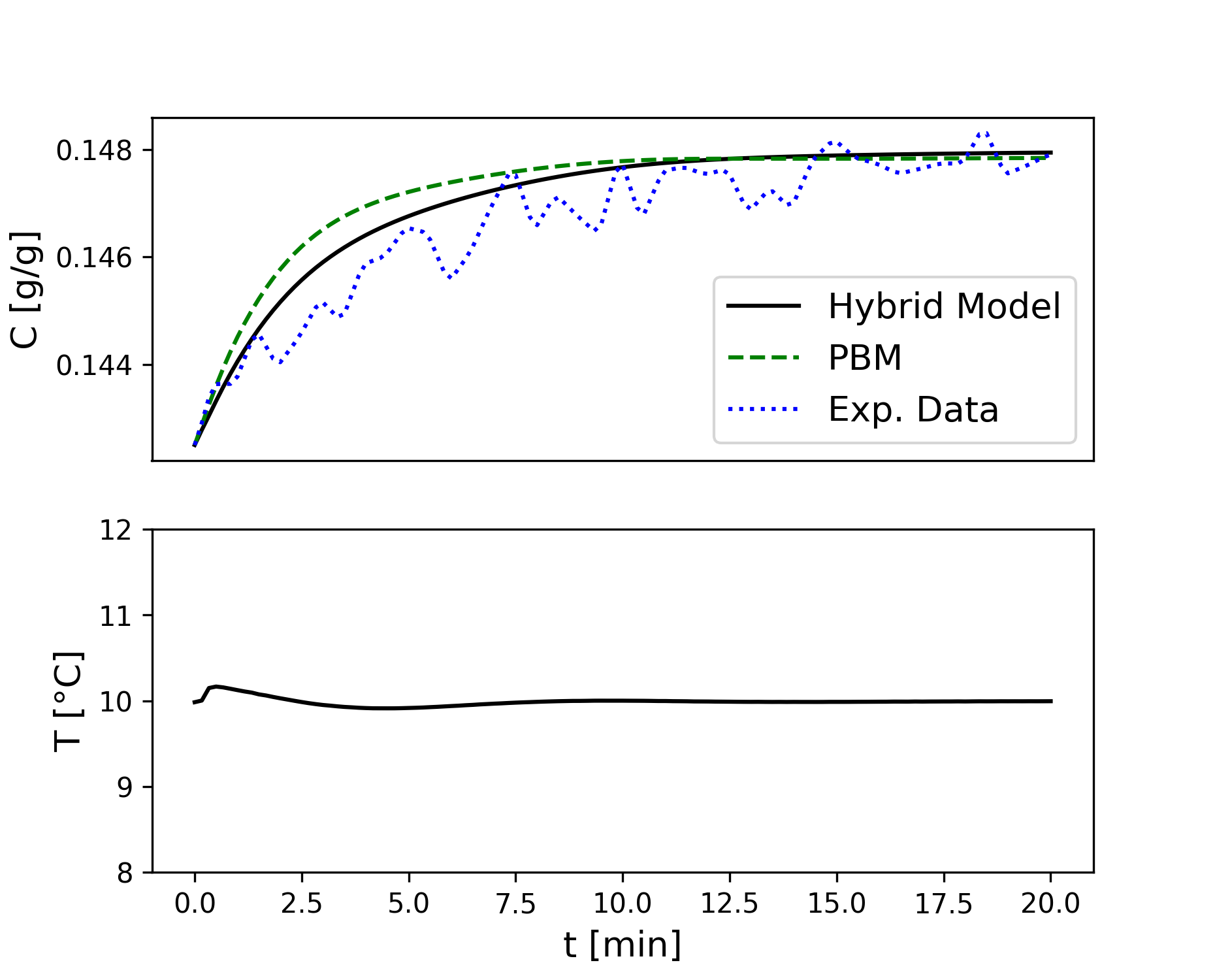}
\caption{Comparison between the UDE-based hybrid model and the phenomenological population balance model (PBM) for paracetamol batch dissolution in ethanol. The figure compares model predictions against experimental concentration trajectories under the evaluated operating conditions. The UDE-based hybrid model provides a closer fit to the observed trajectories within the studied domain, indicating that the learned dissolution-rate term captures the transient behavior effectively. In contrast, the phenomenological PBM retains stronger extrapolation capability outside the training conditions because its dissolution kinetics remain fully constrained by the mechanistic formulation. The figure therefore presents a central trade-off in hybrid modeling, where improved in-domain fitting may be accompanied by weaker extrapolation when the learned component is not sufficiently constrained outside the data region. Adapted from Lima et al.~\cite{lima2025paracetamolude}.}
\label{fig:paracetamol_ude_results}
\end{figure}

The paracetamol case also highlights a practical aspect of UDE-based hybridization. As shown in Figure~\ref{fig:paracetamol_ude_results}, the hybrid model reproduced the experimental concentration trajectories well, indicating that the trainable dissolution-rate term was able to capture the transient behavior effectively. At the same time, the phenomenological population balance model (PBM) retained better extrapolation capability outside the training conditions \cite{lima2025paracetamolude}. This contrast is particularly relevant in PSE because it suggests that UDEs are often most useful when they complement mechanistic knowledge in regions where constitutive uncertainty is dominant, rather than serving as universal substitutes for established first-principles models. In this case, the hybrid model provided a better in-domain description of the observed trajectories, whereas the mechanistic PBM retained an advantage when predictions were required outside the training conditions.

\begin{figure}[htbp]
\centering
\includegraphics[width=0.8\textwidth]{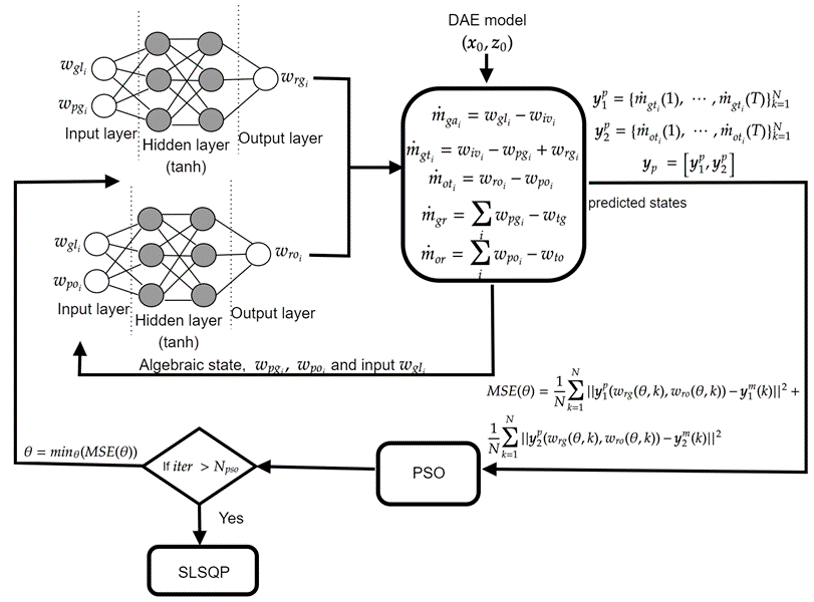}
\caption{Hybrid UDE-based modeling framework for gas-lifted oil production, in which neural networks replace uncertain algebraic relations inside the dynamic process model. Adapted from Faria et al.~\cite{faria2024gaslift}.}
\label{fig:gaslift_hybrid}
\end{figure}

A third representative domain is oil and gas production. Faria et al.~\cite{faria2024gaslift} developed a UDE-based hybrid model for gas-lifted oil production, replacing algebraic equations inside the process model with neural networks. As presented in Figure~\ref{fig:gaslift_hybrid}, this formulation preserves the dynamic process structure while introducing flexibility into uncertain algebraic relations. The authors reported that, in this specific case, the resulting model reduced dependence on unmeasured variables and improved the prediction of both state and algebraic quantities. This example is important because it broadens the discussion beyond separations and crystallization and shows that UDEs can also be useful in systems where the dynamic structure is known, but closure relations are difficult to specify robustly for monitoring, optimization, and control purposes.

Closely related studies by Faria et al.~\cite{faria2024pinncontrol,faria2025gaslift} further broaden the application picture by moving from hybrid modeling toward physics-guided control and optimization. Although these works are not UDE implementations in the strict sense, they are still relevant to this chapter because they show how the same general philosophy extends to process decision-making tasks. In one case, physics-informed neural networks were combined with deep reinforcement learning for tracking control of dynamical systems. In another, economic deep reinforcement learning and PINNs were combined for optimization of gas-lifted well networks. These studies reinforce the broader point that, in PSE, the most useful role of machine learning is often not to replace physical models entirely, but to strengthen the parts of those models that remain uncertain.

Taken together, the applications discussed here show that the relevance of UDEs in PSE is methodological rather than sector-specific. In adsorption and chromatography, they can relax restrictive constitutive assumptions while preserving transport structure, but their success depends strongly on how much mechanistic information is retained and on whether the task is closer to interpolation or extrapolation. In crystallization and dissolution, they can improve the representation of uncertain kinetic terms, although mechanistic PBM formulations may still remain preferable when extrapolation outside the training domain is critical. In oil and gas systems, they can replace uncertain algebraic relations while keeping the process model suitable for dynamic simulation, monitoring, and optimization. Overall, these case studies suggest that UDE-based hybrid models are most effective when the process structure is reliable but selected constitutive relations are uncertain, whereas purely mechanistic models may still be preferable when trusted extrapolation, strong interpretability, or limited data support are the dominant priorities.

\section{Conclusions}

This chapter presented UDEs as a structured and flexible approach to hybrid modeling in PSE. By embedding trainable functions directly into differential-equation models, UDEs make it possible to preserve trusted physical structure while introducing flexibility into uncertain constitutive relations, kinetic terms, or algebraic closures.

The discussion highlighted that the value of UDEs lies not only in predictive performance but also in their ability to combine mechanistic consistency with data-driven adaptability. At the same time, their successful application depends strongly on practical aspects such as model formulation, solver stability, sensitivity analysis, data quality, and extrapolation behavior. In this sense, UDEs should not be viewed as replacements for first principles models, but rather as model-completion frameworks that enhance them where knowledge is imcomplete.

Applications in adsorption, chromatography, crystallization, dissolution, and oil and gas systems illustrate that the relevance of UDEs in PSE is methodological rather than sector-specific. Their usefulness emerges whenever the overall process structure is known but certain embedded relations remain difficult to specify accurately. In this context, UDEs offer a promising direction for the development of hybrid models that are physically meaningful, numerically tractable, and suitable for simulation, optimization, and control.

The application of the UDE framework has shown promising performance in several studies, including improved predictive accuracy, replacement of restrictive empirical expressions, and  better adaptation to changing operating conditions. However, these outcomes are not universal. They depend on the underlying process, the retained mechanistic structure, the quality and coverage of the training data, and how the trainable component is formulated and regularized, with particular sensitivity to data availability in regions of mechanistic uncertainty. UDEs should therefore be viewed as a promising hybrid-modeling strategy, rather than as a general guarantee of improved extrapolation, reduced data requirements, or enhanced robustness.

\section*{Acknowledgments}
The authors acknowledge funding from the Brazilian Coordination for the Improvement of Higher Education Personnel (CAPES, Finance Code 001). Professor Maurício B. de Souza Jr. is grateful for financial support from CNPq, Brazil (Grant No. 304190/2025-0 and 407940/2025-1) and Fundação Carlos Chagas Filho de Amparo à Pesquisa do Estado do Rio de Janeiro (FAPERJ), Brazil (Grant No. E-26/201.148/2022). Professor Argimiro R. Secchi acknowledges financial support from CNPq, Brazil (Grant No. 300744/2025-0).


\end{document}